\documentclass[manuscript]{aastex701}
\usepackage{amsmath}
\usepackage{graphicx}
\usepackage{subcaption} 
\usepackage{threeparttable}
\usepackage{multirow}
\usepackage{booktabs}

\begin{document}

\title{Orbital Elements and Component Masses of X-Ray Binaries from Gaia DR4}

\author[]{Ying-jie Li}
\affiliation{Purple Mountain Observatory, Chinese Academy of Sciences, Nanjing 210008,People’s Republic of China;}
\affiliation{University of Science and Technology of China, Jinzhai Road, Hefei 230026, People’s Republic of China;}
\email[]{}

\author[]{Xianjin Shen}
\affiliation{Purple Mountain Observatory, Chinese Academy of Sciences, Nanjing 210008,People’s Republic of China;}
\affiliation{University of Science and Technology of China, Jinzhai Road, Hefei 230026, People’s Republic of China;}
\email[]{}

\author[]{Dejian Liu}
\affiliation{College of Mathematics and Physics, China Three Gorges University, Yichang 443000, People’s Republic of China;}
\affiliation{Center for Astronomy and Space Sciences, China Three Gorges University, Yichang 443000, People’s Republic of China;}
\email[]{}

\author[]{Zehao Lin}
\affiliation{Purple Mountain Observatory, Chinese Academy of Sciences, Nanjing 210008,People’s Republic of China;}
\email[]{}

\author[]{Jingjing Li}
\affiliation{Purple Mountain Observatory, Chinese Academy of Sciences, Nanjing 210008,People’s Republic of China;}
\affiliation{University of Science and Technology of China, Jinzhai Road, Hefei 230026, People’s Republic of China;}
\email[]{}

\author[]{Kangteng Chang}
\affiliation{College of Mathematics and Physics, China Three Gorges University, Yichang 443000, People’s Republic of China;}
\affiliation{Center for Astronomy and Space Sciences, China Three Gorges University, Yichang 443000, People’s Republic of China;}
\email[]{}

\author[]{Yao Huang}
\affiliation{College of Mathematics and Physics, China Three Gorges University, Yichang 443000, People’s Republic of China;}
\affiliation{Center for Astronomy and Space Sciences, China Three Gorges University, Yichang 443000, People’s Republic of China;}
\email[]{}

\author[]{Xiuhui Chen}
\affiliation{College of Mathematics and Physics, Hunan University of Arts and Science, Changde 415000, People's Republic of China}
\email[]{}

\author[]{Ye Xu}
\altaffiliation{Corresponding Author}
\affiliation{Purple Mountain Observatory, Chinese Academy of Sciences, Nanjing 210008,People’s Republic of China;}
\affiliation{University of Science and Technology of China, Jinzhai Road, Hefei 230026, People’s Republic of China;}
\affiliation{Xinjiang Astronomical Observatory, Chinese Academy of Sciences, Urumqi, Xinjiang, 830011, People's Republic of China}
\email[show]{xuye@pmo.ac.cn} 

\begin{abstract}
Multi-epoch astrometry and radial velocity (RV) measurements from Gaia Data Release 4 (DR4) enable the determination of orbital elements and component masses for X-ray binaries (XBs). In this Letter, we derive these parameters for seven XBs with reliable Gaia DR4 counterparts: 1RXS J161933.6-280736, V$^{\ast}$ V572 Pup, UCAC4 779-021043, V$^{\ast}$ X Per, 4U 1954+31, BD+47 3129, and HD 153295. Gaia astrometry reveals orbital motion in all seven systems for the first time, providing new orbital elements and/or compact-object mass estimates for most of them. Meanwhile, the orbital elements and component masses of four additional systems with possible Gaia counterparts are determined for the first time. These results extend the application of Gaia DR4 multi-epoch astrometry to the study of XBs, providing a basis for future constraints on the compact-object mass distribution and the formation and evolution of XBs. 
\end{abstract}



\section{Introduction} \label{sect:intro}

In X-ray binaries (XBs), a black hole (BH) or neutron star (NS) accretes matter from its companion star, releasing gravitational potential energy and heating the accretion flow to extremely high temperatures. As a result, XBs are among the brightest sources in the X-ray sky \citep{Tauris-van-den-Heuvel2006, Avakyan+2023}. They serve as important probes of extreme accretion physics and strong-field gravitational effects \citep{van-der-Klis2004, Remillard-McClintock2006}, while also providing valuable insights into stellar evolution and environmental effects \citep{Horch2013}.

The mass-transfer mechanism plays a major role in shaping the observational properties of XBs. Mass transfer can occur through either the stellar wind of the companion (the donor) or Roche lobe overflow (RLOF). In either case, the mass of the compact object (the accretor), $M_2$, is a key parameter. The wind-accretion rate depends approximately on $M_2^2$ \citep{Davidson+1973}, while the stability and evolution of RLOF depend strongly on the mass ratio between the accretor and donor, $M_2/M_1$ \citep{Podsiadlowski+2002}. XBs are commonly classified according to the donor mass into high-mass XBs (HMXBs) and low-mass XBs (LMXBs). HMXBs typically have massive donors ($M_1 \gtrsim 5$ $M_{\odot}$) and are predominantly wind-fed, whereas LMXBs generally have low-mass donors ($M_1 \lesssim 1$ $M_{\odot}$) and are predominantly RLOF-fed \citep{Avakyan+2023}. Alternatively, XBs can be classified according to the nature of the compact object into black hole XBs (BHXBs) and neutron star XBs (NSXBs). In particular, the maximum gravitational mass of a nonrotating NS, $2.25^{+0.08}_{-0.07}$ $M_{\odot}$ \citep{Fan+2024}, provides a useful reference threshold.

The principal methods for measuring compact-object masses in compact binaries, including dynamical approaches based on orbital observations and indirect methods based on radiative properties, are summarized in \citet{Li+2026_radio} and the references therein. These methods are also applicable to XBs. Compared with dynamical approaches, indirect methods are generally more model-dependent and subject to additional systematic uncertainties. To date, only 30 BHXBs, including 24 LMXBs and 6 HMXBs, have both mass estimates and measurements of the velocity semi-amplitude of the luminous companion \citep{Rocha+2026}. \citet{Fan+2024} compiled mass estimates for 23 NSXBs, including 12 HMXBs and 4 LMXBs with NS masses determined dynamically, and 7 LMXBs with masses inferred from spectral analyses.

Long-term astrometric monitoring of binary orbital motion provides a direct and relatively model-independent approach to determining binary masses and orbital elements. \citet{Li+2026_radio} presented the first joint astrometric study of the HMXB PSR B1259-63/LS 2883, which is also a gamma-ray binary, combining radio very long baseline interferometry (VLBI) astrometry of the pulsar PSR B1259-63 with Gaia DR4 astrometry of its optically bright companion LS 2883. By relying solely on Keplerian dynamics, they derived the complete orbital elements and masses of both components for the first time. Another example of VLBI astrometric monitoring of a compact binary is the BHXB Cygnus X-1 \citep{Miller-Jones+2021}. Gaia astrometry provides another powerful approach by tracking the orbital motion of the optically visible component, thereby enabling the determination of the compact companion's mass and orbital elements when the mass of the visible star is known \citep[e.g.,][]{Chakrabarti+2023, GaiaBH1+2023, GaiaBH2+2023, GaiaNS1+2024, GaiaNSothers+2024, GaiaBH3+2024, GaiaNS2026, GaiaDR4BH, Li+2026ApJ, Liu+2026, Liu+2026_OB, Shen+2026}.

Gaia Data Release 4 (DR4) provides multi-epoch astrometric and radial velocity (RV) measurements for a vast number of sources, offering new opportunities to determine the orbits of optically visible companions in XBs. Motivated by this capability, we compile a large sample of XBs and candidate systems and combine Gaia DR4 multi-epoch astrometry with available multi-epoch RV measurements to derive their orbital elements, binary mass functions, and, where possible, the masses of both components.

\section{Data and Method} \label{sec:data}

\subsection{Data}\label{sec:data-data}

\citet{Zhang+2025} compiled XBs and candidates primarily from the catalogs of \citet{Avakyan+2023}, \citet{Fortin+2023}, and \citet{Neumann+2023}. We add the catalog of \citet{Fortin+2024} and five systems, bringing the sample to 3981 objects. The five additions are Swift J151857.0-572147 \citep{Castro-Tirado+2023, Peng+2024}, EP J182730.0-095633 \citep{Cheng+2025}, EP J174942.2-384834 \citep{Coti-Zelati+2026}, EP J175257.3-351923 \citep{Huang+2026}, and EP J171159.4-333253 \citep{Cowie+2025, Wang+2026}.

Prior to Gaia DR4, each XB or candidate system was cross-matched with Gaia DR3 to identify possible counterparts. When multiple Gaia sources fell within an XB's positional uncertainty region, the corresponding region was searched for \emph{XMM-Newton} and \emph{Chandra} detections, followed by a search for Gaia sources near each detection. For some systems, such as Ginga 1855-02, no such detections were found, and no counterpart could be assigned. In total, 4705 possible DR3 counterparts were identified for 3879 XBs and candidates. Cross-matching these counterparts with DR4 yielded 6346 Gaia DR4 sources.

Multi-epoch astrometric and RV data were retrieved from Gaia DR4 for these 6346 sources, yielding 6346 astrometric measurements and 98 RV measurements. Three sources, with Gaia DR4 IDs of 3160943617433900672, 5837600152935767680, and 5489434710755238400, are possible double-lined spectroscopic binaries and were therefore excluded from the analysis. PSR B1259$-$63/LS 2883 \citep[Gaia DR4 5862299960127967488;][]{Li+2026_radio} and [MT91] 213 \citep[also known as PSR J2032+4127; Gaia DR4 2067835682818358400;][]{Shen+2026}, both of which were studied in detail in our previous work, were also excluded.

\subsection{Method}\label{sec:data-method}

Gaia along-scan (AL) astrometry \citep{GaiaDR4Astrometry} and RVs \citep{GaiaDR4RV} were filtered and fitted following the approach of \citet{Liu+2026_OB}, who adopted the Keplerian model used for Gaia BH3 \citep{GaiaBH3+2024}.\footnote{\url{https://www.cosmos.esa.int/web/gaia/gaia-bhthree}}
A minimum of 13 AL transits was required. For sources with at least seven RV transits, the astrometry and RVs were fitted jointly (joint fit); otherwise, only the astrometry was fitted (AL-only fit). The Bayesian information criterion (BIC) was used to compare the single-star and binary models. Larger positive values of $\Delta\mathrm{BIC} = \mathrm{BIC}_{\rm single} - \mathrm{BIC}_{\rm binary}$ indicate stronger support for the binary model.

The optically visible companion is assumed to dominate the system's emission, so that both the Gaia photocenter motion and RV measurements trace its orbital motion. Let $P$, $e$, and $i$ denote the orbital period, eccentricity, and inclination, respectively. The RV semi-amplitude, $K_1$, is used for joint fits, whereas the physical semimajor axis, $a_1$, is used for AL-only fits. The angular semimajor axis, $a_{1, \rm ang}$, is converted to a physical length using the parallax. The corresponding inclination-corrected mass functions, defined as $f_M=M_2^3/(M_1+M_2)^2$, are
\begin{equation}\label{equ1}
f_{M,\rm joint} = \frac{P K_1^3 (1-e^2)^{3/2}}{2\pi G \sin^3 i},\;\;\;
f_{M,\rm AL} = \frac{4\pi^2 a_1^3}{G P^2}.
\end{equation}
Given the mass of the optically visible companion, $M_1$, the unseen companion (compact object) mass, $M_2$, is then derived by solving $f_M$. Unless otherwise stated, $M_1$ is adopted from Gaia FLAME \citep{Creevey+26}, with Radial Velocity Spectrometer (RVS)-based estimates preferred over those based on the low-resolution BP/RP spectra (XP).

For joint solutions, the periods from the separate AL and RV fits were required to agree with the joint period to within 10\%. For all solutions, the following criteria were imposed: (i) $\varpi/\varpi_{\rm error} \geq 3$; (ii) $\Delta\mathrm{BIC} \geq 10$; (iii) $f_M/f_{M,\rm error} \geq 3$ and $f_{M,\rm error} < 50$ $M_\odot$; and (iv) a reduced $\chi^2 \lesssim 10$.

\section{Result and Discussion}\label{sec:result}

\begin{figure}[htbp]
    \centering
    \includegraphics[width=\linewidth]{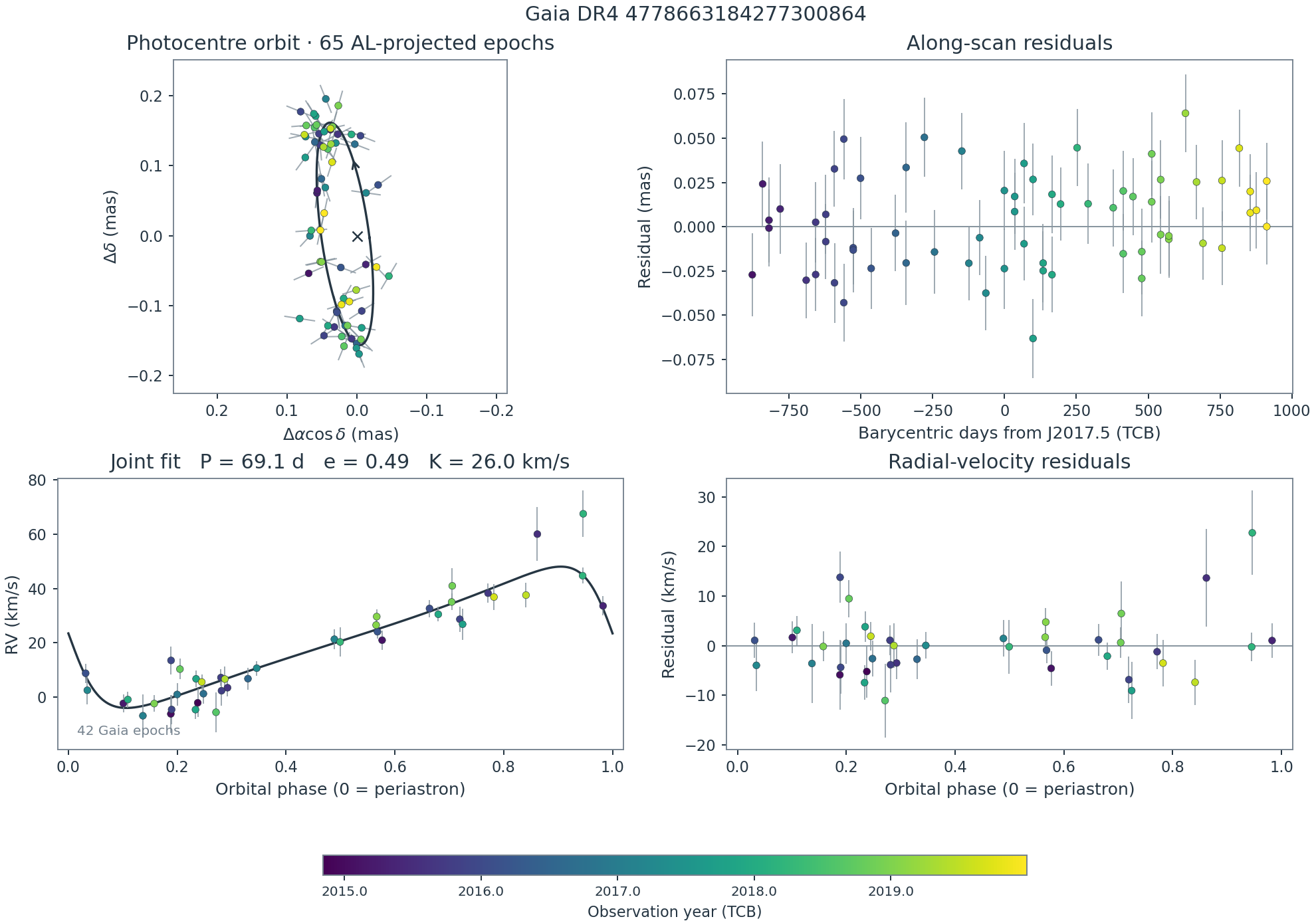}
    \caption{Joint fit to Gaia DR4 4778663184277300864, a possible counterpart of CXOU J041608.3-554604. The left panels show the photocenter orbit projected onto the sky (top), with colors indicating observation epochs, and the RVs folded on the best-fit period (bottom). The right panels show the corresponding AL and RV residuals.
    \label{fig1}}
\end{figure}

\begin{figure}[htbp]
    \centering
    \includegraphics[width=0.6\linewidth]{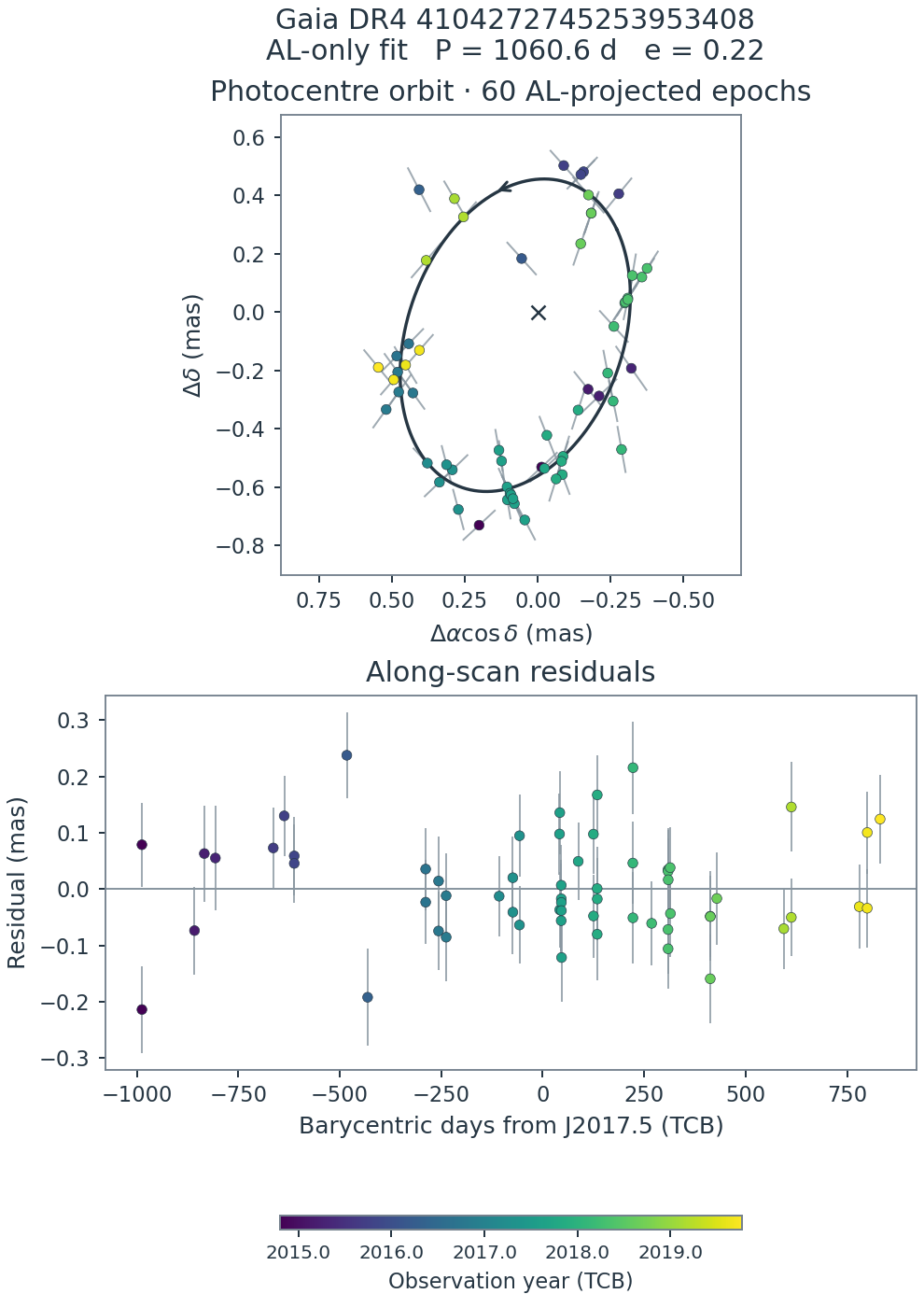}
    \caption{AL-only fit to Gaia DR4 4104272745253953408, a possible counterpart of IGR J18246-1425. The upper panel shows the projected photocenter orbit, with colors indicating observation epochs. The lower panel shows the AL residuals.\label{fig2}}
\end{figure}

A total of 15 sources pass the selection criteria, with the results summarized in Table~\ref{tab:xb_sample}. Figures~\ref{fig1} and~\ref{fig2} illustrate a joint fit and an AL-only fit, respectively. Of these sources, 10 have reduced $\chi^2 \leq 3$, corresponding to the possible XBs 1RXS J161933.6-280736, V$^{\ast}$ V572 Pup, UCAC4 779-021043, CXOU J041608.3-554604, IGR J18246-1425, [ZGV2011] 1, 4U 1918+15, AX J1844.8-0258, GPS 1742-326, and INTREF 806. Four sources have $3 < \chi^2 \leq 10$: V$^{\ast}$ X Per, 4U 1954+31, BD+47 3129, and HD 153295. The remaining source, CXO J003738.3-334308, has a reduced $\chi^2$ of $\sim$10.2. The physical associations between these Gaia DR4 sources and their respective XBs require further investigation. We discuss each system individually below.

\begin{sidewaystable}
    \centering
    \setlength{\tabcolsep}{1.0 pt}
    \tiny
    \caption{Orbital Solutions and Mass Estimates for the X-ray Binary Sample \label{tab:xb_sample}}
    \begin{tabular}{llccccccccccccccc}
      \hline
      \hline
Name & Gaia DR4 ID & $P$ & $P_{\rm pre}$ & $\varpi$ & $e$ & $i$ & $a_{1, \rm ang}$ & $K_1$ & $f_M$ & $M_1$ & F & $M_2$ & $\chi^2$ & $\delta \theta$ & Pos & XB? \\
& & (days) & (days) & (mas) & & (deg) & (mas) & (km s$^{-1}$) & ($M_{\odot}$) & ($M_{\odot}$) & & ($M_{\odot}$) & & (") & (")& \\
(1) & (2) & (3) & (4) & (5) & (6) & (7) & (8) & (9) & (10) & (11) & (12) & (13) & (14) & (15) & (16) & (17) \\
      \hline
1RXS J161933.6-280736	&	6039227323926220544	&	 $192.46 \pm 0.11$   &  192.8        &  $0.460 \pm 0.005$  &  $0.026 \pm 0.008$ &  $94.91 \pm 3.40$  &   $0.224 \pm 0.003$  & $27.47 \pm 0.32$  &   $0.418 \pm 0.016$   &  $1.06_{-0.03}^{+0.03}$ & A   &   $1.34_{-0.03}^{+0.03}$  &  0.7 &	  0.001 & $<$1 (2) & Y \\
V$^{\ast}$ V572 Pup	          &	5548261400354128768	&	  $53.71 \pm 0.05$   &    81.3       &  $0.135 \pm 0.010$  &  $0.269 \pm 0.135$ &  $33.75 \pm 12.54$ &   $0.084 \pm 0.011$  & 		...	          &  $10.979 \pm 3.564$   & $21.28_{-0.14}^{+0.13}$ & B   &  $31.12_{-5.58}^{+5.58}$  &  2.3 &	  0.001 & $<$1 (2) & Y \\
UCAC4 779-021043	    &	1089778926942542592	&	  $31.45 \pm 0.01$   &    ...        &  $2.304 \pm 0.027$  &  $0.282 \pm 0.054$ &  $81.98 \pm 1.94$  &   $0.716 \pm 0.028$  & 		...	          &   $4.046 \pm 0.480$   &  $0.75_{-0.03}^{+0.04}$ & A   &   $5.27_{-0.50}^{+0.50}$  &  1.3 &	  0.004 & $<$1 (2) & Y \\
V$^{\ast}$ X Per$\dagger$	            &	168450545792009600	&	 $253.51 \pm 0.51$   &   250.3       &  $1.566 \pm 0.007$  &  $0.136 \pm 0.029$ & $154.85 \pm 3.49$  &   $0.297 \pm 0.007$  & 		...	          &   $0.014 \pm 0.001$   & $18.16_{-0.48}^{+0.62}$ & B   &   $1.78_{-0.06}^{+0.06}$  &  7.3 &	  0.002 & $<$1 (2) & Y \\
4U 1954+31	          &	2034031438383765760	&	$1424.45 \pm 5.95$   & $\geq$1296.6  &  $0.321 \pm 0.006$  &  $0.151 \pm 0.009$ & $114.61 \pm 1.80$  &   $0.216 \pm 0.004$  &  $4.73 \pm 0.04$  &   $0.020 \pm 0.001$   &  $0.95_{-0.04}^{+0.04}$ & A   &   $0.32_{-0.01}^{+0.01}$  &  4.1 &	  0.003 & $<$1 (2) & Y \\
...	      	          &	...	                    &	               ...   & ...           &  ...                &  ...               &  ...               &   ...                &    ...            &     ...               &          $9_{-2}^{+6}$  & C   &   $1.60_{-0.27}^{+0.43}$  &  ... &	  ...   & ...      & ... \\
BD+47 3129	          &	2083644392294059520	&	$1880.58 \pm 48.44$  &    ...       &  $0.387 \pm 0.004$  &  $0.130 \pm 0.022$ &  $30.67 \pm 2.19$  &   $0.636 \pm 0.011$  & 		...	          &   $0.167 \pm 0.006$   & $34.20_{-0.46}^{+0.49}$ & B   &   $6.52_{-0.11}^{+0.11}$  &  6.2 &	  0.009 & $<$1 (2) & Y \\
HD 153295	            &	5966213219190201856	&	$2043.41 \pm 255.22$ &    ...       &  $0.582 \pm 0.008$  &  $0.373 \pm 0.053$ & $136.24 \pm 3.25$  &   $0.369 \pm 0.040$  & 		...	          &   $0.008 \pm 0.001$   & $33.90_{-0.29}^{+0.36}$ & B   &   $2.20_{-0.11}^{+0.11}$  &  4.4 &	  0.004 & $<$1 (2) & Y \\
CXOU J041608.3-554604	&	4778663184277300864	&	  $69.06 \pm 0.03$   &    ...        &  $1.256 \pm 0.004$  &  $0.489 \pm 0.027$ &  $79.31 \pm 2.24$  &   $0.184 \pm 0.006$  & $26.01 \pm 1.10$  &   $0.088 \pm 0.008$   &  $1.24_{-0.03}^{+0.09}$ & A   &   $0.69_{-0.03}^{+0.04}$  &  1.4 &	 11.189 &  2.5 (5) & Y? \\
IGR J18246-1425	      &	4104272745253953408	&	$1060.58 \pm 11.45$  &    ...        &  $0.765 \pm 0.024$  &  $0.221 \pm 0.063$ &  $47.53 \pm 4.72$  &   $0.557 \pm 0.019$  & 		...	          &   $0.046 \pm 0.007$   &  $1.17_{-0.06}^{+0.06}$ & A   &   $0.51_{-0.03}^{+0.03}$  &  1.3 &	  6.443 &  3.6 (6) & Y? \\
{}[ZGV2011] 1	             &	4055453741774416128	&	 $404.57 \pm 1.77$   &    ...        & $12.780 \pm 1.412$  &  $0.279 \pm 0.052$ &  $75.98 \pm 0.86$  &  $22.347 \pm 1.559$  & 		...	          &   $4.358 \pm 0.817$   &   ...                   & ... &        $\geq$3.541        &  2.1 &	  2.564 &  1.0 (1) & Y? \\
CXO J003738.3-334308	&	5006952069132684288	&	  $31.46 \pm 0.01$   &    ...        &  $1.885 \pm 0.049$  &  $0.340 \pm 0.055$ &  $92.48 \pm 2.98$  &   $1.319 \pm 0.033$  & 		...	          &  $46.200 \pm 4.552$   &  $0.73_{-0.03}^{+0.03}$ & A   &  $47.63_{-4.55}^{+4.55}$  & 10.2 &	  8.588 & $<$1 (8) & Y? \\
4U 1918+15	          &	4319923053168584576	&	   $9.14 \pm 0.00$   &    ...        &  $3.763 \pm 0.005$  &  $0.008 \pm 0.024$ & $111.39 \pm 2.76$  &   $0.085 \pm 0.002$  & $25.10 \pm 0.48$  &   $0.019 \pm 0.001$   &  $1.17_{-0.03}^{+0.03}$ & A   &   $0.35_{-0.01}^{+0.01}$  &  0.7 &	776.087 & 2400 (3) & ? \\
AX J1844.8-0258	      &	4258658226601166080	&	  $60.54 \pm 0.04$   &    ...        &  $0.714 \pm 0.009$  &  $0.380 \pm 0.038$ & $130.45 \pm 5.08$  &   $0.074 \pm 0.005$  & $15.24 \pm 0.71$  &   $0.040 \pm 0.009$   &  $1.49_{-0.08}^{+0.12}$ & A   &   $0.55_{-0.02}^{+0.03}$  &  0.6 &	417.761 &  450 (4) & ? \\
GPS 1742-326	        &	4054053376317937792	&	$1397.06 \pm 86.95$  &    ...        &  $1.857 \pm 0.011$  &  $0.443 \pm 0.177$ &  $89.10 \pm 3.30$  &   $0.220 \pm 0.013$  &  $1.03 \pm 0.18$  &  $0.0001 \pm 0.00003$ &  $1.09_{-0.05}^{+0.05}$ & A   &  $0.05_{-0.004}^{+0.004}$ &  0.2 &	 38.521 &   54 (3) & ? \\
INTREF 806	          &	4055199681549138816	&	$1655.85 \pm 173.63$ &    ...        &  $0.857 \pm 0.040$  &  $0.281 \pm 0.159$ & $104.61 \pm 4.87$  &   $0.971 \pm 0.052$  & 		...	          &   $0.071 \pm 0.021$   &  $1.01_{-0.07}^{+0.10}$ & A   &   $0.56_{-0.08}^{+0.08}$  &  1.1 &	 60.822 &  120 (7) & ? \\
      \hline
    \end{tabular}
    \begin{flushleft}\noindent\textbf{Notes.} 
    Columns (1) and (2) give the XB designation and Gaia DR4 source ID. Columns (3) and (4) give the fitted period and the previously reported period or recurrence interval \citep{Zhang+2025}. Columns (5)--(10) give the parallax, eccentricity, inclination, angular semimajor axis of the photocenter orbit, RV semiamplitude (joint fits only), and inclination-corrected mass function. Columns (11) and (12) give the visible star's mass and its source. A and B denote RVS and XP estimates from Gaia FLAME \citep{Creevey+26}, respectively. C denotes the estimate from \citet{Hinkle+2020} for 4U 1954+31. Column (13) gives the compact object mass inferred from $f_M$ and $M_1$, or a $1\sigma$ lower bound when $M_1$ is unknown. Columns (14)--(16) give the reduced $\chi^2$, angular separation, and XB positional uncertainty. The numbers in parentheses in column (16) refer to (1) \citet{Zhang+2011}, (2) SIMBAD, (3) \citet{Liu+2007}, (4) ATNF \citep{Manchester+2005}, (5) NED, (6) \citet{Fortin+2023}, (7) \citet{Avakyan+2023}, and (8) \citet{Evans+2010}. In column (17), Y, Y?, and ? denote secure, possible, and ambiguous associations, respectively. \\
    $\dagger$: Combining the Gaia-derived $f_M$ in column (10) with the pulsar-timing mass function from \citet{Delgado-Marti+2001} yields $M_2 = 2.15^{+0.28}_{-0.22}\,(\mathrm{stat}) \pm 0.06\,(\mathrm{sys})$ $M_{\odot}$ and $M_1 = 24.6^{+3.1}_{-2.6}\,(\mathrm{stat}) \pm 0.6\,(\mathrm{sys})$ $M_{\odot}$, independently of spectroscopic or photometric mass estimates of the optically visible companion.
    \end{flushleft}
    \label{tab:tableb1}
\end{sidewaystable}

\subsection{XBs Associated with Gaia DR4 Sources}\label{XB:associate}

All seven XBs in this group have previously identified Gaia DR3 counterparts, whose source IDs remain unchanged in DR4. These DR4 sources are therefore adopted as the XB counterparts.

\subsubsection{1RXS J161933.6-280736}\label{XB:1RXS J161933.6-280736}

1RXS J161933.6-280736 (IGR J16194-2810; Gaia DR4 6039227323926220544) is a symbiotic XB, a rare type of LMXB containing an NS \citep{Masetti+2007}. From RVs, light curves, and the broadband spectral energy distribution, \citet{Nagarajan+2024} inferred $P = 192.73 \pm 0.01$ days, an NS mass of $M_2 = 1.23^{+0.05}_{-0.03}$ $M_{\odot}$, and a companion mass of $M_1 = 0.99^{+0.02}_{-0.03}$ $M_{\odot}$.

The first joint astrometric and RV fit for this system directly constrains the inclination to $94.91^\circ \pm 3.40^\circ$ and yields $P = 192.46 \pm 0.11$ days. Adopting the RVS estimate of $M_1 = 1.06 \pm 0.03$ $M_{\odot}$ gives $M_2 = 1.34 \pm 0.03$ $M_{\odot}$, consistent with an NS. The period and inferred mass are consistent with the earlier estimates at the $\sim$2$\sigma$ level. Adopting the donor mass reported by \citet{Nagarajan+2024} brings the two NS mass estimates into agreement at the $\sim$1$\sigma$ level. This agreement provides an independent validation of the reliability of Gaia DR4 multi-epoch data for determining the orbital elements and component masses of compact binaries. 

\subsubsection{V$^{\ast}$ V572 Pup}\label{XB:V_V572_Pup}

V$^{\ast}$ V572 Pup (Gaia DR4 5548261400354128768) is an HMXB \citep{Motch+1997} with a B0.2 IV Be star. \citet{Reig+2001} linked the formation and dissipation of its circumstellar disk to X-ray outbursts recurring roughly every 81.3 days. Subsequent photometry did not establish this interval or any other period as the orbital period \citep[e.g.,][]{Kaderhandt2017}.

Gaia astrometry favors a shorter period of $53.71 \pm 0.05$ days. Adopting the XP estimate of $M_1 = 21.28_{-0.14}^{+0.13}$ $M_{\odot}$ yields the first mass estimate of $M_2 = 31.12 \pm 5.58$ $M_{\odot}$. Even in the limiting case $M_1 = 0$ $M_{\odot}$, the $1\sigma$ lower bound on $M_2$ is $7.415$ $M_{\odot}$, well above the estimated maximum NS mass. The solution thus favors a BH, although the modest significance of the mass function ($f_M/f_{M,\rm error}=3.08$) warrants caution.

The central mass estimate exceeds the mass of the BH in Cygnus X-1 ($21 \pm 2$ $M_{\odot}$), one of the most massive BHs known in Galactic HMXBs \citep{Miller-Jones+2021, Jiang2024}. Galactic Be star--BH binaries have long been elusive \citep{Belczynski-Ziolkowski2009}. One other candidate is HD 96670, with $M_{\rm BH} \approx 6.2$ $M_{\odot}$ \citep{Fortin+2023}. Confirming a massive BH in V$^{\ast}$ V572 Pup would therefore provide a direct constraint on the formation channels of Be-star binaries and the formation of BHs. 

\subsubsection{UCAC4 779-021043}\label{XB:UCAC4 779-021043}

\citet{Schlegel+2003} detected UCAC4 779-021043 (Gaia DR4 1089778926942542592) toward NGC 2403 with \emph{Chandra}. \citet{Mineo+2012} included it in their HMXB catalog. \citet{Binder+2015} reported rapid X-ray variability and suggested that an NS might be accreting from the wind of a late-type giant. Using multiwavelength photometry, \emph{TESS} light curves, and Gaia astrometry, \citet{Merc+2020} instead identified the optical source as a single active foreground K dwarf at $\sim$415 pc, with an effective temperature of $\sim$4275 K and a mass of $\sim$0.7 $M_{\odot}$. Spectroscopy confirmed the active K-dwarf classification \citep{Dubovsk+2021}.

Gaia DR4 reveals orbital motion for the first time, with $P = 31.45 \pm 0.01$ days and $\varpi = 2.304 \pm 0.027$ mas. The RVS mass of $M_1 = 0.75_{-0.03}^{+0.04}$ $M_{\odot}$ agrees with the K-dwarf classification. The inferred compact object mass of $M_2 = 5.27 \pm 0.50$ points to a BH in a foreground LMXB. 

\subsubsection{V$^{\ast}$ X Per}\label{XB:V_X_Per}

V$^{\ast}$ X Per (Gaia DR4 168450545792009600) is a classical Be/X-ray binary containing an O9.5 III--B0 V star and an NS \citep{Sanjurjo-Ferrin+2026}. Pulsar timing gives $P = 250.3 \pm 0.6$ days and a mass function $f_{\rm M, pulsar} = (M_1 \sin i)^3/(M_1+M_2)^2 = 1.61 \pm 0.05$ $M_{\odot}$ \citep{Delgado-Marti+2001}. Gaia traces the other component, yielding $f_{M} = M_2^3/(M_1+M_2)^2 = 0.014 \pm 0.001$ $M_\odot$ and $i=154.85^\circ \pm 3.49^\circ$. Combining the two mass functions and the inclination determines both masses independently of photometric or spectroscopic estimates of the Be star's mass \citep{Shen+2026}. The resulting masses are $M_2 = 2.15^{+0.28}_{-0.22}$ $M_\odot$ for the NS and $M_1 = 24.6^{+3.1}_{-2.6}$ $M_\odot$ for the optically visible companion.

The astrometric period of $253.51 \pm 0.51$ days exceeds the timing period. We account for this difference as a systematic uncertainty and obtain
$M_2 = 2.15^{+0.28}_{-0.22}\,(\text{stat}) \pm 0.06\,(\text{sys})$ $M_{\odot}$, and $M_1 = 24.6^{+3.1}_{-2.6}\,(\text{stat}) \pm 0.6\,(\text{sys})$ $M_{\odot}$.
The NS mass agrees with the accretion-torque estimate of $2.03 \pm 0.17$ $M_\odot$ \citep{Yatabe+2018} and lies near the estimated maximum mass of a nonrotating NS \citep{Fan+2024}. 

\subsubsection{4U 1954+31}\label{XB: 4U 1954+31}

Long classified as an LMXB or symbiotic XB, 4U 1954+31 (Gaia DR4 2034031438383765760) is the only known HMXB with an M-type supergiant and an NS. \citet{Hinkle+2020} established this classification using Gaia parallax and spectroscopy and inferred $P \geq 1296.6$ days. Our joint fit gives $P = 1424.45 \pm 5.95$ days, consistent with this lower bound.

The inferred accretor mass depends on the adopted donor mass. The RVS estimate of $M_1 \sim 0.95$ $M_\odot$ implies $M_2 \simeq 0.32$ $M_\odot$. Given the supergiant classification, we favor $M_1 = 9_{-2}^{+6}$ $M_\odot$ from \citet{Hinkle+2020}, which yields $M_2 = 1.60_{-0.27}^{+0.43}$ $M_\odot$, consistent with the identification of the system as an HMXB consisting of an M-type supergiant and an NS.

\subsubsection{BD+47 3129}\label{XB: BD+47 3129}

For HMXB BD+47 3129 \citep[Gaia DR4 2083644392294059520;][]{Motch+1997}, \citet{Naze+2022} found two possible RV periods, 26.11 and 137 days, implying $M_2 = 0.2$--$0.7$ $M_{\odot}$. The Gaia astrometric period is longer, $1880.58 \pm 48.44$ days. Adopting the XP mass $M_1 = 34.20_{-0.46}^{+0.49}$ $M_{\odot}$ yields $M_2 = 6.52 \pm 0.11$ $M_{\odot}$. Even the lower donor mass of $\sim$13 $M_\odot$ adopted by \citet{Naze+2022} gives $M_2 = 3.45 \pm 0.04$ $M_{\odot}$. Both estimates favor a BH HMXB if the astrometric orbit traces the XB.
 
\subsubsection{HD 153295}\label{XB:HD 153295}

The first astrometric orbit is obtained for the HMXB HD 153295 \citep[Gaia DR4 5966213219190201856;][]{Zhang+2025}, with $P=2043.41\pm255.22$ days. Adopting the XP mass $M_1 = 33.90_{-0.29}^{+0.36}$ $M_{\odot}$ yields $M_2 = 2.2 \pm 0.11$ $M_{\odot}$. This value is consistent with a massive NS and lies close to the estimated maximum NS mass. HD 153295 is thus identified as an NS HMXB.

\subsection{XBs Possibly Associated with Gaia DR4 Sources}\label{XB:possible-ass}

The following four Gaia sources lie outside the reported positional uncertainties of the XBs. We report the orbits of the Gaia sources and discuss their implications if the proposed associations are correct.

\subsubsection{CXOU J041608.3-554604}\label{XB:CXOU J041608.3-554604}

CXOU J041608.3-554604 was discovered as an LMXB candidate in observations of the lensing galaxy NGC 1553 \citep{Blanton+2001}. The nearest Gaia DR3 source has ID 4778663184277300864, which remains unchanged in Gaia DR4. The two sources may be associated; however, their angular separation of $\sim$11.2$''$ exceeds the positional uncertainty of CXOU J041608.3-554604 ($\sim$2.5$''$), and the proposed association therefore requires further verification.

The joint fit (Figure~\ref{fig1}) gives $P = 69.06 \pm 0.03$ days. With the RVS mass $M_1 = 1.24_{-0.03}^{+0.09}$ $M_{\odot}$, the inferred compact object mass is $M_2 = 0.69_{-0.03}^{+0.04}$ $M_{\odot}$, supporting its classification as an LMXB. An association would place the system in the Galactic foreground.

\subsubsection{IGR J18246-1425}\label{XB:IGR J18246-1425}

\citet{Fortin+2023} list IGR J18246-1425 as an HMXB, possibly with a Be donor \citep{Belczynski-Ziolkowski2009}. Several DR4 sources match the nearest DR3 source (4104272745253953408). The one retaining this ID has an orbital solution (Figure~\ref{fig2}) and appears in the quality-filtered \texttt{gaiadr4.gaia\_source} table \citep{GaiaDR4Content}. It may therefore be associated with IGR J18246-1425. However, their angular separation of $\sim$6.4$''$ is slightly larger than the positional uncertainty of the XB ($\sim$3.6$''$), and the association requires further verification.

The astrometric period of Gaia DR4 4104272745253953408 is $1060.58 \pm 11.45$ days. The RVS donor mass ($M_1 \sim 1.17$ $M_{\odot}$) implies $M_2 = 0.51 \pm 0.03$ $M_{\odot}$, but the donor appears too light to be a Be star. Adopting $M_1 = 5$ or 8 $M_{\odot}$ instead gives $M_2 \sim 1.27$ or $\sim$1.71 $M_{\odot}$, respectively. Both the donor type and the XB classification remain uncertain.

\subsubsection{[ZGV2011] 1}\label{XB:[ZGV2011] 1}

Several DR4 sources match the DR3 source (4055453741758058368) nearest LMXB [ZGV2011] 1 \citep{Zhang+2011}. The source with an orbital solution, DR4 4055453741774416128, appears in \texttt{gaiadr4.all\_source\_astrometry} (which contains astrometric parameters for nearly all Gaia DR4 sources) but is absent from \texttt{gaiadr4.gaia\_source} \citep{GaiaDR4Content}. This Gaia source may be associated with [ZGV2011] 1. However, their angular separation of $\sim$2.6$''$ is slightly larger than the positional uncertainty of the XB ($\sim$1.0$''$), and the association requires further verification.

An astrometric fit to Gaia DR4 source 4055453741774416128 yields $P = 404.57 \pm 1.77$ days and $f_M = 4.358 \pm 0.817$ $M_{\odot}$. Although $M_1$ is unknown, $M_2 \geq f_M$ for any nonnegative $M_1$. The $1\sigma$ lower bound of $3.541$ $M_{\odot}$ therefore makes [ZGV2011] 1 a BH candidate if the association is confirmed.

\subsubsection{CXO J003738.3-334308}\label{XB: CXO J003738.3-334308}

\citet{Mineo+2012} classified CXO J003738.3-334308 as an HMXB in the Cartwheel Galaxy. The nearest DR3 source (5006952069132684288) retains its ID in DR4. Thus, the two sources may be associated. However, their angular separation of $\sim$8.6$''$ exceeds the positional uncertainty of CXO J003738.3-334308 ($<$1$''$), and the proposed association requires further verification.

The Gaia orbit gives $P = 31.46 \pm 0.01$ days. With the RVS mass $M_1 = 0.73 \pm 0.03$ $M_{\odot}$, the inferred BH mass is $M_2 = 47.63 \pm 4.55$ $M_{\odot}$. This mass would substantially exceed that of the most massive known Galactic BH in HMXBs \citep{Miller-Jones+2021, Jiang2024}. However, the large residuals (reduced $\chi_\nu^2 = 10.2$) cast doubt on the orbital solution itself. Both the orbit and the association require confirmation before this source can be interpreted as an LMXB hosting an unusually massive BH.

\subsection{XBs with Uncertain Gaia DR4 Associations}\label{XB:large_err}

The large positional uncertainties of 4U 1918+15, AX J1844.8-0258, GPS 1742-326, and INTREF 806 result in multiple possible DR3 matches, making their associations with the Gaia DR4 sources listed in Table~\ref{tab:xb_sample} uncertain. For these four DR4 sources, the $1\sigma$ upper bounds on $M_2$ are all $\lesssim$0.64 $M_\odot$. These results are provided for reference only, and no further conclusions are drawn about the nature of their compact objects.

\section{Summary and Conclusions}


Gaia DR4 multi-epoch astrometry and radial velocity (RV) measurements enable the determination of orbital elements and component masses for X-ray binaries (XBs). We identify seven XBs with reliable Gaia counterparts and derive their orbital solutions and component masses, mostly for the first time. Orbital solutions and mass estimates are also obtained for four additional sources with possible Gaia counterparts, while four others cannot be reliably associated with Gaia sources.

Seven sources with confirmed Gaia counterparts:
\begin{enumerate}
\item[1] \textbf{1RXS J161933.6-280736:} For the first time, a joint fit to the astrometric orbit and RV data directly constrains the orbital inclination. We further confirm this system as an NS LMXB.

\item[2] \textbf{V$^{\ast}$ X Per:} By combining pulsar timing with the orbital solution of the companion derived here, the component masses are determined to be $M_2 = 2.15^{+0.28}_{-0.22}\,(\text{stat}) \pm 0.06\,(\text{sys})$ $M_{\odot}$ and $M_1 = 24.6^{+3.1}_{-2.6}\,(\text{stat}) \pm 0.6\,(\text{sys})$ $M_{\odot}$. This provides the first unambiguous identification of the compact object as an NS, establishing the system as an NS HMXB.

\item[3] \textbf{UCAC4 779-021043:} Previously considered an HMXB in the NGC 2403 galaxy and subsequently proposed to be a single foreground dwarf star, this source is identified here for the first time as a BH LMXB consisting of a foreground dwarf star and a BH, with a BH mass of $\sim$5.3 $M_{\odot}$ and an orbital period of $\sim$31.5 days.

\item[4] \textbf{V$^{\ast}$ V572 Pup:} An orbital period of $\sim$53.7 days and, for the first time, a BH mass of $\sim$31.1 $M_{\odot}$ are determined, establishing this system as a BH HMXB. It may be one of the rare Be+BH XBs in the Galaxy.

\item[5] \textbf{4U 1954+31:} For the first time, a well-constrained orbital period of $\sim$1424.5 days and a compact-object mass are obtained from joint fit. If the optical companion is the previously identified M-type supergiant with a mass of $\sim$9 $M_{\odot}$, the compact object has a mass of $\sim$1.6 $M_{\odot}$, consistent with an NS, identifying the system as an NS HMXB.

\item[6] \textbf{BD+47 3129:} An orbital period of $\sim$1880.6 days is obtained. Depending on the adopted mass of optical visible star, the inferred compact-object mass is $\sim$3.5–6.5 $M_{\odot}$, supporting its classification as a BH HMXB.

\item[7] \textbf{HD 153295:} For the first time, the orbital elements and component masses are determined, yielding an NS mass of $\sim$2.2 $M_{\odot}$ and an orbital period of $\sim$2043.1 days. This identifies HD 153295 as an NS HMXB.
\end{enumerate}

Four additional sources with possible Gaia counterparts: Although the nearest Gaia sources lie slightly outside the positional uncertainty regions of the corresponding XBs, their proximity and well-constrained orbital solutions make them likely counterparts. The results are summarized below:
\begin{enumerate}
\item[1] \textbf{CXOU J041608.3-554604:} The source is likely Galactic. For the first time, its orbital elements and component masses are determined from joint fit, yielding a compact-object candidate mass of $\sim$0.69 $M_{\odot}$ and an orbital period of $\sim$69.1 days, suggesting a possible LMXB classification.

\item[2] \textbf{[ZGV2011] 1:} For the first time, its orbital elements and mass function are determined, yielding a BH mass lower limit of $\gtrsim$3.5 $M_{\odot}$ and an orbital period of $\sim$404.6 days, suggesting a possible BH LMXB.

\item[3] \textbf{IGR J18246-1425:} For the first time, its orbital elements are determined, yielding an orbital period of $\sim$1060.6 days. Adopting the Gaia RVS-based mass of $M_1\sim1.1$ $M_{\odot}$ gives $M_2\sim0.5$ $M_{\odot}$. Under an HMXB scenario, assuming a more massive $M_1$, the inferred compact-object mass increases to $\sim$1.3--1.7 $M_{\odot}$ or higher.

\item[4] \textbf{CXO J003738.3$-$334308:} For the first time, its orbital elements and component masses are determined, yielding a BH mass of $\sim$47.6 $M_{\odot}$ and an orbital period of $\sim$31.5 days, suggesting a possible BH LMXB.
\end{enumerate}

\begin{acknowledgments}
This work was funded by the National
Key R\&D Program of China (grant No. 2024YFA1611504);
the NSFC grants 12403077, 12403041, 12503071, and
11933011; the Xinjiang Talent Development Fund (No. XJRC-2025-KJ-YJ-CXPT-180); the Quantum Science and Technology National Science and Technology Major Project (grant No. 2024ZD0300304); and the Key
Laboratory for Radio Astronomy. This work has made use of data from the European Space Agency (ESA) mission \emph{Gaia} (\url{www.cosmos.esa.int/gaia}), processed by the Gaia Data Processing and Analysis Consortium (DPAC, \url{www.cosmos.esa.int/web/gaia/dpac/consortium}). 
\end{acknowledgments}

\bibliography{sample701}{}

@ARTICLE{Jiang2024,
       author = {{Jiang}, Jiachen},
        title = "{Fifty Years After the Discovery of the First Stellar-Mass Black Hole: A Review of Cyg X-1}",
      journal = {Galaxies},
         year = 2024,
        month = nov,
       volume = {12},
       number = {6},
          eid = {80},
        pages = {80},
          doi = {10.3390/galaxies12060080},
archivePrefix = {arXiv},
       eprint = {2411.12507},
 primaryClass = {astro-ph.HE},
       adsurl = {https://scixplorer.org/abs/2024Galax..12...80J}
}

@ARTICLE{Chakrabarti+2023,
       author = {{Chakrabarti}, Sukanya and {Simon}, Joshua D. and {Craig}, Peter A. and {Reggiani}, Henrique and {Brandt}, Timothy D. and {Guhathakurta}, Puragra and {Dalba}, Paul A. and {Kirby}, Evan N. and {Chang}, Philip and {Hey}, Daniel R. and et al.},
        title = "{A Noninteracting Galactic Black Hole Candidate in a Binary System with a Main-sequence Star}",
      journal = {\aj},
         year = 2023,
        month = jul,
       volume = {166},
       number = {1},
          eid = {6},
        pages = {6},
          doi = {10.3847/1538-3881/accf21},
archivePrefix = {arXiv},
       eprint = {2210.05003},
 primaryClass = {astro-ph.GA},
       adsurl = {https://scixplorer.org/abs/2023AJ....166....6C}
}

@ARTICLE{Belczynski-Ziolkowski2009,
       author = {{Belczynski}, Krzysztof and {Ziolkowski}, Janusz},
        title = "{On the Apparent Lack of Be X-Ray Binaries with Black Holes}",
      journal = {\apj},
         year = 2009,
        month = dec,
       volume = {707},
       number = {2},
        pages = {870-877},
          doi = {10.1088/0004-637X/707/2/870},
archivePrefix = {arXiv},
       eprint = {0907.4990},
 primaryClass = {astro-ph.GA},
       adsurl = {https://scixplorer.org/abs/2009ApJ...707..870B}
}

@ARTICLE{Yatabe+2018,
       author = {{Yatabe}, Fumiaki and {Makishima}, Kazuo and {Mihara}, Tatehiro and {Nakajima}, Motoki and {Sugizaki}, Mutsumi and {Kitamoto}, Shunji and {Yoshida}, Yuki and {Takagi}, Toshihiro},
        title = "{An application of the Ghosh \& Lamb model to the accretion-powered X-ray pulsar X Persei}",
      journal = {\pasj},
         year = 2018,
        month = oct,
       volume = {70},
       number = {5},
          eid = {89},
        pages = {89},
          doi = {10.1093/pasj/psy088},
archivePrefix = {arXiv},
       eprint = {1807.06252},
 primaryClass = {astro-ph.HE},
       adsurl = {https://scixplorer.org/abs/2018PASJ...70...89Y}
}

@ARTICLE{Delgado-Marti+2001,
       author = {{Delgado-Mart{\'\i}}, Hugo and {Levine}, Alan M. and {Pfahl}, Eric and {Rappaport}, Saul A.},
        title = "{The Orbit of X Persei and Its Neutron Star Companion}",
      journal = {\apj},
         year = 2001,
        month = jan,
       volume = {546},
       number = {1},
        pages = {455-468},
          doi = {10.1086/318236},
archivePrefix = {arXiv},
       eprint = {astro-ph/0004258},
 primaryClass = {astro-ph},
       adsurl = {https://scixplorer.org/abs/2001ApJ...546..455D}
}

@ARTICLE{Sanjurjo-Ferrin+2026,
       author = {{Sanjurjo-Ferr{\'\i}n}, G. and {Torrej{\'o}n}, J.~M. and {Rodes-Roca}, J.~J. and {Postnov}, K. and {Planelles-Villalva}, J. and {Oskinova}, L.},
        title = "{A thousand looks at X Persei: X-ray spectroscopy at high time resolution}",
      journal = {\aap},
         year = 2026,
        month = sep,
       volume = {713},
          eid = {A73},
        pages = {A73},
          doi = {10.1051/0004-6361/202557967},
archivePrefix = {arXiv},
       eprint = {2606.09579},
 primaryClass = {astro-ph.HE},
       adsurl = {https://scixplorer.org/abs/2026A&A...713A..73S}
}

@ARTICLE{Naze+2022,
       author = {{Naz{\'e}}, Ya{\"e}l and {Rauw}, Gregor and {Czesla}, Stefan and {Smith}, Myron A. and {Robrade}, Jan},
        title = "{Velocity monitoring of {\ensuremath{\gamma}} Cas stars reveals their binarity status}",
      journal = {\mnras},
         year = 2022,
        month = feb,
       volume = {510},
       number = {2},
        pages = {2286-2304},
          doi = {10.1093/mnras/stab3378},
archivePrefix = {arXiv},
       eprint = {2111.09579},
 primaryClass = {astro-ph.SR},
       adsurl = {https://scixplorer.org/abs/2022MNRAS.510.2286N}
}

@ARTICLE{Hinkle+2020,
       author = {{Hinkle}, Kenneth H. and {Lebzelter}, Thomas and {Fekel}, Francis C. and {Straniero}, Oscar and {Joyce}, Richard R. and {Prato}, Lisa and {Karnath}, Nicole and {Habel}, Nolan},
        title = "{The M Supergiant High-mass X-Ray Binary 4U 1954+31}",
      journal = {\apj},
         year = 2020,
        month = dec,
       volume = {904},
       number = {2},
          eid = {143},
        pages = {143},
          doi = {10.3847/1538-4357/abbe01},
archivePrefix = {arXiv},
       eprint = {2010.01081},
 primaryClass = {astro-ph.SR},
       adsurl = {https://scixplorer.org/abs/2020ApJ...904..143H}
}

@ARTICLE{Blanton+2001,
       author = {{Blanton}, Elizabeth L. and {Sarazin}, Craig L. and {Irwin}, Jimmy A.},
        title = "{Diffuse Gas and Low-Mass X-Ray Binaries in the Chandra Observation of the S0 Galaxy NGC 1553}",
      journal = {\apj},
         year = 2001,
        month = may,
       volume = {552},
       number = {1},
        pages = {106-119},
          doi = {10.1086/320461},
archivePrefix = {arXiv},
       eprint = {astro-ph/0012481},
 primaryClass = {astro-ph},
       adsurl = {https://scixplorer.org/abs/2001ApJ...552..106B}
}

@ARTICLE{Reig+2001,
       author = {{Reig}, P. and {Negueruela}, I. and {Buckley}, D.~A.~H. and {Coe}, M.~J. and {Fabregat}, J. and {Haigh}, N.~J.},
        title = "{The Be/X-ray binary LS 992/RX J0812.4-3114: Physical parameters and long-term variability}",
      journal = {\aap},
         year = 2001,
        month = feb,
       volume = {367},
        pages = {266-272},
          doi = {10.1051/0004-6361:20000238},
archivePrefix = {arXiv},
       eprint = {astro-ph/0011305},
 primaryClass = {astro-ph},
       adsurl = {https://scixplorer.org/abs/2001A&A...367..266R}
}

@ARTICLE{Motch+1997,
       author = {{Motch}, C. and {Haberl}, F. and {Dennerl}, K. and {Pakull}, M. and {Janot-Pacheco}, E.},
        title = "{New massive X-ray binary candidates from the ROSAT Galactic Plane Survey. I. Results from a cross-correlation with OB star catalogues.}",
      journal = {\aap},
         year = 1997,
        month = jul,
       volume = {323},
        pages = {853-875},
          doi = {10.48550/arXiv.astro-ph/9611122},
archivePrefix = {arXiv},
       eprint = {astro-ph/9611122},
 primaryClass = {astro-ph},
       adsurl = {https://scixplorer.org/abs/1997A&A...323..853M}
}

@phdthesis{Kaderhandt2017,
  author = {Kaderhandt, Lena Maria},
  title = {Photometric Variability of Emission-Line Stars},
  school = {Ruhr-Universit{\"a}t Bochum},
  year = {2017},
  type = {Doctoral dissertation},
  note = {URN: urn:nbn:de:hbz:294-51618},
  url = {https://hss-opus.ub.rub.de/opus4/frontdoor/index/index/docId/5161}
}

@ARTICLE{Dubovsk+2021,
       author = {{Dubovsk}, Pavol A. and {Merc}, Jaroslav and {Glis}, Rudolf and {Wolf}, Marek},
        title = "{Spectroscopic Confirmation of the Active Dwarf Nature of 2MASS J073634156538548}",
      journal = {Research Notes of the American Astronomical Society},
         year = 2021,
        month = jan,
       volume = {5},
       number = {1},
          eid = {11},
        pages = {11},
          doi = {10.3847/2515-5172/abdb26},
       adsurl = {https://scixplorer.org/abs/2021RNAAS...5...11D}
}

@ARTICLE{Merc+2020,
       author = {{Merc}, J. and {G{\'a}lis}, R. and {K{\'a}ra}, J. and {Wolf}, M. and {Vra{\v{s}}{\v{t}}{\'a}k}, M.},
        title = "{The nature of the symbiotic candidate 2MASS J07363415+6538548 in the field of NGC 2403}",
      journal = {\mnras},
         year = 2020,
        month = dec,
       volume = {499},
       number = {2},
        pages = {2116-2123},
          doi = {10.1093/mnras/staa3063},
archivePrefix = {arXiv},
       eprint = {2009.14784},
 primaryClass = {astro-ph.SR},
       adsurl = {https://scixplorer.org/abs/2020MNRAS.499.2116M}
}

@ARTICLE{Binder+2015,
       author = {{Binder}, B. and {Williams}, B.~F. and {Eracleous}, M. and {Plucinsky}, P.~P. and {Gaetz}, T.~J. and {Anderson}, S.~F. and {Skillman}, E.~D. and {Dalcanton}, J.~J. and {Kong}, A.~K.~H. and {Weisz}, D.~R.},
        title = "{The Chandra Local Volume Survey. I. The X-Ray Point Source Populations of NGC 55, NGC 2403, and NGC 4214}",
      journal = {\aj},
         year = 2015,
        month = sep,
       volume = {150},
       number = {3},
          eid = {94},
        pages = {94},
          doi = {10.1088/0004-6256/150/3/94},
archivePrefix = {arXiv},
       eprint = {1507.01999},
 primaryClass = {astro-ph.HE},
       adsurl = {https://scixplorer.org/abs/2015AJ....150...94B}
}

@ARTICLE{Mineo+2012,
       author = {{Mineo}, S. and {Gilfanov}, M. and {Sunyaev}, R.},
        title = "{X-ray emission from star-forming galaxies - I. High-mass X-ray binaries}",
      journal = {\mnras},
         year = 2012,
        month = jan,
       volume = {419},
       number = {3},
        pages = {2095-2115},
          doi = {10.1111/j.1365-2966.2011.19862.x},
archivePrefix = {arXiv},
       eprint = {1105.4610},
 primaryClass = {astro-ph.HE},
       adsurl = {https://scixplorer.org/abs/2012MNRAS.419.2095M}
}

@ARTICLE{Schlegel+2003,
       author = {{Schlegel}, Eric M. and {Pannuti}, Thomas G.},
        title = "{Chandra-detected X-Ray Sources in the Nearby Spiral Scd Galaxy NGC 2403}",
      journal = {\aj},
         year = 2003,
        month = jun,
       volume = {125},
       number = {6},
        pages = {3025-3036},
          doi = {10.1086/374990},
       adsurl = {https://scixplorer.org/abs/2003AJ....125.3025S}
}

@ARTICLE{Nagarajan+2024,
       author = {{Nagarajan}, Pranav and {El-Badry}, Kareem and {Lam}, Casey and {Reggiani}, Henrique},
        title = "{The Symbiotic X-Ray Binary IGR J16194-2810: A Window on the Future Evolution of Wide Neutron Star Binaries From Gaia}",
      journal = {\pasp},
         year = 2024,
        month = jul,
       volume = {136},
       number = {7},
          eid = {074202},
        pages = {074202},
          doi = {10.1088/1538-3873/ad5dfd},
archivePrefix = {arXiv},
       eprint = {2405.17560},
 primaryClass = {astro-ph.SR},
       adsurl = {https://scixplorer.org/abs/2024PASP..136g4202N}
}

@ARTICLE{Masetti+2007,
       author = {{Masetti}, N. and {Landi}, R. and {Pretorius}, M.~L. and {Sguera}, V. and {Bird}, A.~J. and {Perri}, M. and {Charles}, P.~A. and {Kennea}, J.~A. and {Malizia}, A. and {Ubertini}, P.},
        title = "{IGR J16194-2810: a new symbiotic X-ray binary}",
      journal = {\aap},
         year = 2007,
        month = jul,
       volume = {470},
       number = {1},
        pages = {331-337},
          doi = {10.1051/0004-6361:20077509},
archivePrefix = {arXiv},
       eprint = {0704.3682},
 primaryClass = {astro-ph},
       adsurl = {https://scixplorer.org/abs/2007A&A...470..331M}
}

@ARTICLE{GaiaDR4RV,
       author = {{Blomme}, R. and {Fr{\'e}mat}, Y. and {Marchal}, O. and {Sartoretti}, P. and {Guerrier}, A. and {Katz}, D. and {Panuzzo}, P. and {Seabroke}, G.~M. and {Benson}, K. and {Haigron}, R. and {Lobel}, A. and {Smith}, M. and {Baker}, S. and {Barbier}, A. and {Casamiquela}, L. and {Chosson}, D. and {Cropper}, M. and {Damerdji}, Y. and {Di Matteo}, P. and {Dolding}, C. and {Gosset}, E. and {Hottier}, C. and {Mazeh}, T. and {Royer}, F. and {Snaith}, O. and {Soubiran}, C. and {Vanel}, O. and {Weingrill}, K. and {Bashi}, D. and {Brouillet}, N. and {Caffau}, E. and {Chemin}, L. and {David}, M. and {Faigler}, S. and {Leclerc}, N. and {Th{\'e}venin}, F. and {Crifo}, F. and {Huckle}, H.~E. and {Jasniewicz}, G. and {Plum}, G. and {Samaras}, N. and {Turon}, C. and {Viala}, Y.},
        title = "{Gaia Data Release 4: Epoch Radial Velocity Spectrometer spectra and radial velocities}",
      journal = {arXiv e-prints},
         year = 2026,
        month = dec,
          eid = {arXiv:2612.04042},
        pages = {arXiv:2612.04042},
          doi = {10.48550/arXiv.2612.04042},
archivePrefix = {arXiv},
       eprint = {2612.04042},
 primaryClass = {astro-ph.SR},
       adsurl = {https://scixplorer.org/abs/2026arXiv261204042B}
}

@ARTICLE{Cheng+2025,
       author = {{Cheng}, H.~Q. and {Zhao}, Q.~C. and {Tao}, L. and {Feng}, H. and {Coti Zelati}, F. and {Pan}, H.~W. and {Wang}, A.~L. and {Wang}, Y.~N. and {Ge}, M.~Y. and {Rau}, A. and et al.},
        title = "{Einstein Probe Discovery of EP J182730.0{\ensuremath{-}}095633: A New Black Hole X-Ray Binary Candidate in Faint Outburst?}",
      journal = {\apjl},
         year = 2025,
        month = oct,
       volume = {991},
       number = {2},
          eid = {L41},
        pages = {L41},
          doi = {10.3847/2041-8213/adf104},
archivePrefix = {arXiv},
       eprint = {2507.12876},
 primaryClass = {astro-ph.HE},
       adsurl = {https://ui.adsabs.harvard.edu/abs/2025ApJ...991L..41C}
}

@ARTICLE{Coti-Zelati+2026,
       author = {{Coti Zelati}, F. and {Marino}, A. and {Wang}, Y.~L. and {Veresvarska}, M. and {Rea}, N. and {Guillot}, S. and {Buckley}, D.~A.~H. and {Rawat}, N. and {Motta}, S.~E. and {Xu}, Y. and et al.},
        title = "{Multiwavelength Outburst Activity from EP J174942.2-384834: A Very Faint X-Ray Transient Discovered by Einstein Probe}",
      journal = {\apj},
         year = 2026,
        month = jun,
       volume = {1003},
       number = {2},
          eid = {224},
        pages = {224},
          doi = {10.3847/1538-4357/ae66f9},
archivePrefix = {arXiv},
       eprint = {2605.05303},
 primaryClass = {astro-ph.HE},
       adsurl = {https://ui.adsabs.harvard.edu/abs/2026ApJ..1003..224C}
}

@ARTICLE{Huang+2026,
       author = {{Huang}, G.~L. and {Zhao}, Q.~C. and {Tao}, L. and {Coleiro}, A. and {Rau}, A. and {Brennan}, S. and {Dai}, C.~Y. and {Soria}, R. and {Cangemi}, F. and {Coti Zelati}, F. and et al.},
        title = "{Discovery of EP J175257.3─351923 as a candidate black hole low-mass X-ray binary}",
      journal = {\aap},
         year = 2026,
        month = jul,
       volume = {712},
          eid = {L1},
        pages = {L1},
          doi = {10.1051/0004-6361/202660291},
archivePrefix = {arXiv},
       eprint = {2606.10566},
 primaryClass = {astro-ph.HE},
       adsurl = {https://ui.adsabs.harvard.edu/abs/2026A&A...712L...1H}
}

@ARTICLE{Wang+2026,
       author = {{Wang}, Y.~L. and {Coti Zelati}, F. and {Parent}, E. and {Marino}, A. and {Rea}, N. and {Dhillon}, V.~S. and {Blanco-Pozo}, J. and {Ribas}, I. and {Littlefair}, S.~P. and {Yang}, Z.~H. and et al.},
        title = "{Einstein Probe Discovery of EP J171159.4─333253: An Eclipsing Neutron Star Low-mass X-Ray Binary with Clocked Bursts}",
      journal = {\apj},
         year = 2026,
        month = may,
       volume = {1003},
       number = {1},
          eid = {22},
        pages = {22},
          doi = {10.3847/1538-4357/ae5bb2},
archivePrefix = {arXiv},
       eprint = {2601.11784},
 primaryClass = {astro-ph.HE},
       adsurl = {https://ui.adsabs.harvard.edu/abs/2026ApJ..1003...22W}
}

@ARTICLE{Peng+2024,
       author = {{Peng}, Jing-Qiang and {Zhang}, Shu and {Shui}, Qing-Cang and {Zhang}, Shuang-Nan and {Kong}, Ling-Da and {Chen}, Yu-Peng and {Wang}, Peng-Ju and {Ji}, Long and {Qu}, Jin-Lu and {Tao}, Lian and {Ge}, Ming-Yu and {Chang}, Zhi and {Li}, Jian and {Li}, Zhao-sheng and {Yu}, Zhuo-Li and {Yan}, Zhe},
        title = "{NICER, NuSTAR, and Insight-HXMT Views to the Newly Discovered Black Hole X-Ray Binary Swift J1727.8-1613}",
      journal = {\apjl},
         year = 2024,
        month = jan,
       volume = {960},
       number = {2},
          eid = {L17},
        pages = {L17},
          doi = {10.3847/2041-8213/ad17ca},
archivePrefix = {arXiv},
       eprint = {2503.01223},
 primaryClass = {astro-ph.HE},
       adsurl = {https://ui.adsabs.harvard.edu/abs/2024ApJ...960L..17P}
}

@ARTICLE{Castro-Tirado+2023,
       author = {{Castro-Tirado}, A.~J. and {Sanchez-Ramirez}, R. and {Caballero-Garcia}, M.~D. and {Perez-Garcia}, I. and {Fernandez-Garcia}, E. and {Guziy}, S. and {Hu}, Y.-D. and {Blazek}, M. and {Hermelo}, I. and {Pinter}, V. and {Meintjes}, P.~J. and {van Heerden}, H.~J. and {Martin-Carrillo}, A. and {Hanlon}, L. and {Hiriart}, D. and {Lee}, W.~H. and {Carrasco-Garcia}, I.~M. and {Park}, I.~H. and {Gritsevich}, M. and {Castellon}, A. and {Perez del Pulgar}, C.~J. and {Reina}, A.},
        title = "{Optical spectroscopy of Swift J1727.8-1613 confirms a new low-mass X-ray binary hosting a black hole candidate}",
      journal = {The Astronomer's Telegram},
         year = 2023,
        month = aug,
       volume = {16208},
        pages = {1},
       adsurl = {https://ui.adsabs.harvard.edu/abs/2023ATel16208....1C}
}

@ARTICLE{Cowie+2025,
       author = {{Cowie}, F.~J. and {Hughes}, A.~K. and {Fender}, R.~P. and {Motta}, S. and {X-KAT Collaboration}},
        title = "{Discovery of the radio counterpart of EP J171159.4-333253/EP250623a with MeerKAT}",
      journal = {The Astronomer's Telegram},
         year = 2025,
        month = jul,
       volume = {17258},
        pages = {1},
       adsurl = {https://ui.adsabs.harvard.edu/abs/2025ATel17258....1C}
}

@ARTICLE{Neumann+2023,
       author = {{Neumann}, M. and {Avakyan}, A. and {Doroshenko}, V. and {Santangelo}, A.},
        title = "{XRBcats: Galactic High Mass X-ray Binary Catalogue★}",
      journal = {\aap},
         year = 2023,
        month = sep,
       volume = {677},
          eid = {A134},
        pages = {A134},
          doi = {10.1051/0004-6361/202245728},
archivePrefix = {arXiv},
       eprint = {2303.16137},
 primaryClass = {astro-ph.HE},
       adsurl = {https://ui.adsabs.harvard.edu/abs/2023A&A...677A.134N}
}

@ARTICLE{Li+2026ApJ,
       author = {{Li}, Ying-jie and {Shen}, Xianjin and {Lin}, Zehao and {Li}, Jingjing and {Liu}, Dejian and {Chang}, Kangteng and {Huang}, Yao and {Wu}, Zhenyu and {Shi}, Jianrong and {Xu}, Ye},
        title = "{Gaia DR3 Compact Binary Candidates Constrained by Radial Velocity Measurements}",
      journal = {\apj},
         year = 2026,
        month = nov,
       volume = {1012},
       number = {1},
          eid = {74},
        pages = {74},
          doi = {10.3847/1538-4357/aeaee6},
archivePrefix = {arXiv},
       eprint = {2610.34715},
 primaryClass = {astro-ph.SR},
       adsurl = {https://scixplorer.org/abs/2026ApJ..1012...74L}
}

@article{Liu+2026_OB,
  author = {{Liu}, Dejian and {Liu}, Linyu and {Chang}, Kangteng and {Huang}, Yao and {Li}, Yingjie and {Shen}, Xianjin and {Lin}, Zehao and {Li}, Jingjing and {Xu}, Ye},
  title = "{A Gaia DR4 Search for Massive Unseen Compact Companions in SDSS-V Hot-Star Targets}",
  journal = {arXiv e-prints},
  year = 2026,
  month = dec,
  eid = {arXiv:2612.21534},
  pages = {arXiv:2612.21534},
  archivePrefix = {arXiv},
  eprint = {2612.21534},
  primaryClass = {astro-ph.SR},
  doi = {10.48550/arXiv.2612.21534},
  adsurl = {https://scixplorer.org/abs/arXiv:2612.21534/abstract}
}

@article{Shen+2026,
  author = {{Shen}, Xianjin and {Liu}, Dejian and others},
  title = "{Orbital Properties of PSR J2032+4127 and PSR J2108+4516 Revealed by Gaia DR4}",
  journal = {arXiv e-prints},
  year = 2026,
  month = dec,
  eid = {arXiv:2612.20889},
  pages = {arXiv:2612.20889},
  archivePrefix = {arXiv},
  eprint = {2612.20889},
  primaryClass = {astro-ph.HE},
  doi = {10.48550/arXiv.2612.20889},
  adsurl = {https://scixplorer.org/abs/arXiv:2612.20889/abstract}
}

@article{GaiaDR4Astrometry,
       author = {{Hern{\'a}ndez}, J. and {Lindegren}, L. and {Klioner}, S. and {Bastian}, U. and {Bombrun}, A. and {Crowley}, C. and {Gerlach}, E. and {Ramos-Lerate}, M. and {Steidelm{\"u}ller}, H. and {Casta{\~n}eda}, J. and {Davidson}, M. and {Rowell}, N. and {de Torres}, A. and {Delgado}, A. and {Sahlmann}, J. and {Teyssier}, D. and {Hobbs}, D. and {Dolgakov}, I. and {Geyer}, R. and {Meichsner}, J. and {Torra}, F. and {Biermann}, M. and {Lammers}, U. and {Ortiz de Landaluce}, I. and {Gaillard}, N. and {Fabricius}, C. and {Portell}, J. and {Gracia-Abril}, G. and {Abbas}, U. and {Abreu Aramburu}, A. and {Akhmetov}, V.~S. and {Altmann}, M. and {Balaguer-N{\'u}{\~n}ez}, L. and {Balog}, Z. and {Barache}, C. and {Becciani}, U. and {Bernet}, M. and {Bertolotto}, C. and {Bertone}, S. and {Bianchi}, L. and {Bouquillon}, S. and {Brown}, A.~G.~A. and {Bucciarelli}, B. and {Busonero}, D. and {Butkevich}, A.~G. and {Buzzi}, R. and {Cabezas}, D. and {Cancelliere}, R. and {C{\'a}novas}, H. and {Carlucci}, T. and {Cesare}, V. and {Charlot}, P. and {Crosta}, M. and {Drimmel}, R. and {Esquej}, P. and {Fernandez Centeno}, A. and {Fern{\'a}ndez-Hern{\'a}ndez}, J. and {Fienga}, A. and {Filipello}, L. and {Fraile Garcia}, E. and {Gai}, M. and {Garralda Torres}, N. and {Guerra}, R. and {Guti{\'e}rrez-S{\'a}nchez}, R. and {Hambly}, N.~C. and {Hilger}, T. and {Hurtado Moreno}, J. and {Jordan}, S. and {Jorissen}, A. and {Lattanzi}, M.~G. and {Liao}, S. and {Licata}, E. and {Lister}, T.~A. and {L{\"o}ffler}, W. and {L{\'o}pez-Miralles}, J. and {Manche}, H. and {Marchant}, J.~M. and {Mar{\'\i}n Pina}, D. and {Mart{\'\i}n-Fleitas}, J.~M. and {Masip}, A. and {McMillan}, P.~J. and {Mignard}, F. and {Mints}, A. and {Molina}, D. and {Montero}, A. and {Mora}, A. and {Morbidelli}, R. and {Mudimadugula}, R. and {Nu{\~n}ez Campos}, M. and {Pagani}, C. and {Panuzzo}, P. and {del Peloso}, E.~F. and {Perina}, S. and {Poggio}, E. and {Prusti}, T. and {Re Fiorentin}, P. and {Riva}, A. and {Sagrist{\`a} Sell{\'e}s}, A. and {Sanchez Gimenez}, V. and {Sarasso}, M. and {Sciacca}, E. and {Serpell}, E. and {Smart}, R.~L. and {Souami}, D. and {Spagna}, A. and {Steele}, I.~A. and {Stuhlinger}, M. and {Taris}, F. and {Utrilla}, E. and {Vecchiato}, A. and {Villar}, E. and {Weingrill}, K.},
        title = "{Gaia Data Release 4: The astrometric solution}",
      journal = {arXiv e-prints},
         year = 2026,
        month = dec,
          eid = {arXiv:2612.03167},
        pages = {arXiv:2612.03167},
archivePrefix = {arXiv},
       eprint = {2612.03167},
 primaryClass = {astro-ph.GA},
       adsurl = {https://scixplorer.org/abs/2026arXiv261203167H}
}

@article{GaiaDR4Content,
  author = {{Gaia Collaboration} and {Brown}, A.~G.~A. and {Vallenari}, A. and {Sahlmann}, J. and others},
  title = "{Gaia Data Release 4. Content and Properties}",
  journal = {\aap},
  year = 2026,
  month = dec,
  eid = {arXiv:2612.06191},
  pages = {arXiv:2612.06191},
  archivePrefix = {arXiv},
  eprint = {2612.06191},
  primaryClass = {astro-ph.IM},
  doi = {10.48550/arXiv.2612.06191},
  adsurl = {https://scixplorer.org/abs/arXiv:2612.06191/abstract}
}

@ARTICLE{GaiaNS2026,
       author = {{El-Badry}, Kareem and {Latham}, David W. and {Rix}, Hans-Walter and {Bieryla}, Allyson and {Buchhave}, Lars A. and {Shahaf}, Sahar and {Mazeh}, Tsevi and {M{\"u}ller-Horn}, Johanna and {Nagarajan}, Pranav and {Yamaguchi}, Natsuko and et al.},
        title = "{Spectroscopic follow-up of compact object binary candidates from Gaia DR3: White dwarfs, neutron stars, black holes, and the parallax zeropoint}",
      journal = {The Open Journal of Astrophysics},
         year = 2026,
        month = oct,
       volume = {9},
        pages = {72274},
          doi = {10.33232/001c.172274},
archivePrefix = {arXiv},
       eprint = {2608.06453},
 primaryClass = {astro-ph.SR},
       adsurl = {https://scixplorer.org/abs/2026OJAp....972274E}
}

@article{GaiaDR4BH,
       author = {{Gaia Collaboration} and {Mazeh}, T. and {Panuzzo}, P. and {Holl}, B. and {El-Badry}, K. and {Babusiaux}, C. and {Bastian}, U. and {Binnenfeld}, A. and {Eyer}, L. and {Jorissen}, A. and et al.},
        title = "{Gaia Data Release 4: Dormant black holes discovered in binaries}",
      journal = {arXiv e-prints},
         year = 2026,
        month = dec,
          eid = {arXiv:2612.04279},
        pages = {arXiv:2612.04279},
archivePrefix = {arXiv},
       eprint = {2612.04279},
 primaryClass = {astro-ph.SR},
       adsurl = {https://scixplorer.org/abs/2026arXiv261204279G}
}

@ARTICLE{Li+2026_radio,
       author = {{Li}, Yingjie and {Shen}, Xianjin and {Lin}, Zehao and {Liu}, Dejian and {Chang}, Kangteng and {Li}, Jingjing and {Huang}, Yao and {Chen}, Xiuhui and {Xu}, Ye},
        title = "{Geometric Determination of Both Component Masses and Orbital Elements in PSR B1259-63/LS 2883}",
      journal = {arXiv e-prints},
         year = 2026,
        month = dec,
          eid = {arXiv:2612.15999},
        pages = {arXiv:2612.15999},
          doi = {10.48550/arXiv.2612.15999},
archivePrefix = {arXiv},
       eprint = {2612.15999},
 primaryClass = {astro-ph.SR},
       adsurl = {https://scixplorer.org/abs/2026arXiv261215999L}
}

@ARTICLE{Evans+2010,
       author = {{Evans}, Ian N. and {Primini}, Francis A. and {Glotfelty}, Kenny J. and {Anderson}, Craig S. and {Bonaventura}, Nina R. and {Chen}, Judy C. and {Davis}, John E. and {Doe}, Stephen M. and {Evans}, Janet D. and {Fabbiano}, Giuseppina and {Galle}, Elizabeth C. and {Gibbs}, II, Danny G. and {Grier}, John D. and {Hain}, Roger M. and {Hall}, Diane M. and {Harbo}, Peter N. and {He}, Xiangqun Helen and {Houck}, John C. and {Karovska}, Margarita and {Kashyap}, Vinay L. and {Lauer}, Jennifer and {McCollough}, Michael L. and {McDowell}, Jonathan C. and {Miller}, Joseph B. and {Mitschang}, Arik W. and {Morgan}, Douglas L. and {Mossman}, Amy E. and {Nichols}, Joy S. and {Nowak}, Michael A. and {Plummer}, David A. and {Refsdal}, Brian L. and {Rots}, Arnold H. and {Siemiginowska}, Aneta and {Sundheim}, Beth A. and {Tibbetts}, Michael S. and {Van Stone}, David W. and {Winkelman}, Sherry L. and {Zografou}, Panagoula},
        title = "{The Chandra Source Catalog}",
      journal = {\apjs},
         year = 2010,
        month = jul,
       volume = {189},
       number = {1},
        pages = {37-82},
          doi = {10.1088/0067-0049/189/1/37},
archivePrefix = {arXiv},
       eprint = {1005.4665},
 primaryClass = {astro-ph.HE},
       adsurl = {https://ui.adsabs.harvard.edu/abs/2010ApJS..189...37E}
}

@ARTICLE{Fortin+2023,
       author = {{Fortin}, Francis and {Garc{\'\i}a}, Federico and {Simaz Bunzel}, Adolfo and {Chaty}, Sylvain},
        title = "{A catalogue of high-mass X-ray binaries in the Galaxy: from the INTEGRAL to the Gaia era}",
      journal = {\aap},
         year = 2023,
        month = mar,
       volume = {671},
          eid = {A149},
        pages = {A149},
          doi = {10.1051/0004-6361/202245236},
archivePrefix = {arXiv},
       eprint = {2302.02656},
 primaryClass = {astro-ph.HE},
       adsurl = {https://ui.adsabs.harvard.edu/abs/2023A&A...671A.149F}
}

@ARTICLE{Manchester+2005,
       author = {{Manchester}, R.~N. and {Hobbs}, G.~B. and {Teoh}, A. and {Hobbs}, M.},
        title = "{The Australia Telescope National Facility Pulsar Catalogue}",
      journal = {\aj},
         year = 2005,
        month = apr,
       volume = {129},
       number = {4},
        pages = {1993-2006},
          doi = {10.1086/428488},
archivePrefix = {arXiv},
       eprint = {astro-ph/0412641},
 primaryClass = {astro-ph},
       adsurl = {https://scixplorer.org/abs/2005AJ....129.1993M}
}

@ARTICLE{Liu+2007,
       author = {{Liu}, Q.~Z. and {van Paradijs}, J. and {van den Heuvel}, E.~P.~J.},
        title = "{A catalogue of low-mass X-ray binaries in the Galaxy, LMC, and SMC (Fourth edition)}",
      journal = {\aap},
         year = 2007,
        month = jul,
       volume = {469},
       number = {2},
        pages = {807-810},
          doi = {10.1051/0004-6361:20077303},
archivePrefix = {arXiv},
       eprint = {0707.0544},
 primaryClass = {astro-ph},
       adsurl = {https://ui.adsabs.harvard.edu/abs/2007A&A...469..807L}
}

@ARTICLE{Zhang+2011,
       author = {{Zhang}, Z. and {Gilfanov}, M. and {Voss}, R. and {Sivakoff}, G.~R. and {Kraft}, R.~P. and {Brassington}, N.~J. and {Kundu}, A. and {Jord{\'a}n}, A. and {Sarazin}, C.},
        title = "{Luminosity functions of LMXBs in different stellar environments}",
      journal = {\aap},
         year = 2011,
        month = sep,
       volume = {533},
          eid = {A33},
        pages = {A33},
          doi = {10.1051/0004-6361/201116936},
archivePrefix = {arXiv},
       eprint = {1103.4486},
 primaryClass = {astro-ph.HE},
       adsurl = {https://ui.adsabs.harvard.edu/abs/2011A&A...533A..33Z}
}

@ARTICLE{Creevey+26,
       author = {{Creevey}, O.~L. and {Andrae}, R. and {Baudeau}, N. and {Bellas-Velidis}, I. and {Delchambre}, L. and {Drimmel}, R. and {Fouesneau}, M. and {Fr{\'e}mat}, Y. and {Garabato}, D. and {Hatzidimitriou}, D. and et al.},
        title = "{Gaia Data Release 4: The astrophysical parameters}",
      journal = {arXiv e-prints},
         year = 2026,
        month = dec,
          eid = {arXiv:2612.04802},
        pages = {arXiv:2612.04802},
          doi = {10.48550/arXiv.2612.04802},
archivePrefix = {arXiv},
       eprint = {2612.04802},
 primaryClass = {astro-ph.GA},
       adsurl = {https://scixplorer.org/abs/2026arXiv261204802C}
}

@ARTICLE{Zhang+2025,
       author = {{Zhang}, Jia and {Zhang}, Guo-Bao and {Zhu}, Li-Ying and {Qian}, Sheng-Bang and {Zhou}, Xiao and {Zhao}, Er-Gang},
        title = "{The Bimodal Distribution of Donor Stars in X-Ray Binaries}",
      journal = {\pasp},
         year = 2025,
        month = oct,
       volume = {137},
       number = {10},
          eid = {104202},
        pages = {104202},
          doi = {10.1088/1538-3873/ae0369},
archivePrefix = {arXiv},
       eprint = {2510.14524},
 primaryClass = {astro-ph.SR},
       adsurl = {https://ui.adsabs.harvard.edu/abs/2025PASP..137j4202Z}
}

@ARTICLE{Fortin+2024,
       author = {{Fortin}, F. and {Kalsi}, A. and {Garc{\'\i}a}, F. and {Simaz-Bunzel}, A. and {Chaty}, S.},
        title = "{A catalogue of low-mass X-ray binaries in the Galaxy: From the INTEGRAL to the Gaia era}",
      journal = {\aap},
         year = 2024,
        month = apr,
       volume = {684},
          eid = {A124},
        pages = {A124},
          doi = {10.1051/0004-6361/202347908},
archivePrefix = {arXiv},
       eprint = {2401.11931},
 primaryClass = {astro-ph.HE},
       adsurl = {https://scixplorer.org/abs/2024A&A...684A.124F}
}

@ARTICLE{Fan+2024,
       author = {{Fan}, Yi-Zhong and {Han}, Ming-Zhe and {Jiang}, Jin-Liang and {Shao}, Dong-Sheng and {Tang}, Shao-Peng},
        title = "{Maximum gravitational mass MTOV=2.25-0.07+0.08M{\ensuremath{\odot}} inferred at about 3\% precision with multimessenger data of neutron stars}",
      journal = {\prd},
         year = 2024,
        month = feb,
       volume = {109},
       number = {4},
          eid = {043052},
        pages = {043052},
          doi = {10.1103/PhysRevD.109.043052},
archivePrefix = {arXiv},
       eprint = {2309.12644},
 primaryClass = {astro-ph.HE},
       adsurl = {https://scixplorer.org/abs/2024PhRvD.109d3052F}
}

@ARTICLE{Rocha+2026,
       author = {{Rocha}, L{\'\i}via S. and {Pires}, Nathalia and {de S{\'a}}, Lucas M. and {Martins}, Bianca B. and {Bar{\~a}o}, Lucas G. and {Sampaio}, Guilherme R.~C. and {Rodrigues}, Davi V. and {Takahashi}, Rachel M.~G. and {de Avellar}, M.~G.~B. and {Horvath}, J.~E. and et al.},
        title = "{The Galactic Black Hole Mass Distribution}",
      journal = {\apjs},
         year = 2026,
        month = nov,
       volume = {287},
       number = {1},
          eid = {20},
        pages = {20},
          doi = {10.3847/1538-4365/aea6ab},
archivePrefix = {arXiv},
       eprint = {2609.14154},
 primaryClass = {astro-ph.HE},
       adsurl = {https://scixplorer.org/abs/2026ApJS..287...20R}
}

@ARTICLE{Podsiadlowski+2002,
       author = {{Podsiadlowski}, Ph. and {Rappaport}, S. and {Pfahl}, E.~D.},
        title = "{Evolutionary Sequences for Low- and Intermediate-Mass X-Ray Binaries}",
      journal = {\apj},
         year = 2002,
        month = feb,
       volume = {565},
       number = {2},
        pages = {1107-1133},
          doi = {10.1086/324686},
archivePrefix = {arXiv},
       eprint = {astro-ph/0107261},
 primaryClass = {astro-ph},
       adsurl = {https://scixplorer.org/abs/2002ApJ...565.1107P}
}

@ARTICLE{Davidson+1973,
       author = {{Davidson}, Kris and {Ostriker}, Jeremiah P.},
        title = "{Neutron-Star Accretion in a Stellar Wind: Model for a Pulsed X-Ray Source}",
      journal = {\apj},
         year = 1973,
        month = jan,
       volume = {179},
        pages = {585-598},
          doi = {10.1086/151897},
       adsurl = {https://scixplorer.org/abs/1973ApJ...179..585D}
}

@ARTICLE{Avakyan+2023,
       author = {{Avakyan}, A. and {Neumann}, M. and {Zainab}, A. and {Doroshenko}, V. and {Wilms}, J. and {Santangelo}, A.},
        title = "{XRBcats: Galactic low-mass X-ray binary catalogue}",
      journal = {\aap},
         year = 2023,
        month = jul,
       volume = {675},
          eid = {A199},
        pages = {A199},
          doi = {10.1051/0004-6361/202346522},
archivePrefix = {arXiv},
       eprint = {2303.16168},
 primaryClass = {astro-ph.HE},
       adsurl = {https://scixplorer.org/abs/2023A&A...675A.199A}
}

@ARTICLE{Remillard-McClintock2006,
       author = {{Remillard}, Ronald A. and {McClintock}, Jeffrey E.},
        title = "{X-Ray Properties of Black-Hole Binaries}",
      journal = {\araa},
         year = 2006,
        month = sep,
       volume = {44},
       number = {1},
        pages = {49-92},
          doi = {10.1146/annurev.astro.44.051905.092532},
archivePrefix = {arXiv},
       eprint = {astro-ph/0606352},
 primaryClass = {astro-ph},
       adsurl = {https://scixplorer.org/abs/2006ARA&A..44...49R}
}

@ARTICLE{van-der-Klis2004,
       author = {{van der Klis}, M.},
        title = "{Challenges in X-ray binary timing: current and future}",
      journal = {Advances in Space Research},
         year = 2004,
        month = jan,
       volume = {34},
       number = {12},
        pages = {2646-2656},
          doi = {10.1016/j.asr.2003.03.063},
       adsurl = {https://scixplorer.org/abs/2004AdSpR..34.2646V}
}

@INCOLLECTION{Tauris-van-den-Heuvel2006,
       author = {{Tauris}, T.~M. and {van den Heuvel}, E.~P.~J.},
        title = "{Formation and evolution of compact stellar X-ray sources}",
    booktitle = {Compact stellar X-ray sources},
         year = 2006,
       editor = {{Lewin}, Walter H.~G. and {van der Klis}, Michiel},
       volume = {39},
        pages = {623-665},
          doi = {10.48550/arXiv.astro-ph/0303456},
       adsurl = {https://scixplorer.org/abs/2006csxs.book..623T}
}

@INCOLLECTION{Horch2013,
       author = {{Horch}, Elliott},
        title = "{Binaries and Multiple Stellar Systems}",
    booktitle = {Planets, Stars and Stellar Systems. Volume 4: Stellar Structure and Evolution},
         year = 2013,
       editor = {{Oswalt}, Terry D. and {Barstow}, Martin A.},
       volume = {4},
    publisher = {Springer Science+Business Media Dordrecht},        
        pages = {653},
          doi = {10.1007/978-94-007-5615-1_13},
       adsurl = {https://ui.adsabs.harvard.edu/abs/2013pss4.book..653H}
}

@ARTICLE{Miller-Jones+2021,
       author = {{Miller-Jones}, James C.~A. and {Bahramian}, Arash and {Orosz}, Jerome A. and {Mandel}, Ilya and {Gou}, Lijun and {Maccarone}, Thomas J. and {Neijssel}, Coenraad J. and {Zhao}, Xueshan and {Zi{\'o}{\l}kowski}, Janusz and {Reid}, Mark J. and {Uttley}, Phil and {Zheng}, Xueying and {Byun}, Do-Young and {Dodson}, Richard and {Grinberg}, Victoria and {Jung}, Taehyun and {Kim}, Jeong-Sook and {Marcote}, Benito and {Markoff}, Sera and {Rioja}, Mar{\'\i}a J. and {Rushton}, Anthony P. and {Russell}, David M. and {Sivakoff}, Gregory R. and {Tetarenko}, Alexandra J. and {Tudose}, Valeriu and {Wilms}, Joern},
        title = "{Cygnus X-1 contains a 21-solar mass black hole{\textemdash}Implications for massive star winds}",
      journal = {Science},
         year = 2021,
        month = mar,
       volume = {371},
       number = {6533},
        pages = {1046-1049},
          doi = {10.1126/science.abb3363},
archivePrefix = {arXiv},
       eprint = {2102.09091},
 primaryClass = {astro-ph.HE},
       adsurl = {https://ui.adsabs.harvard.edu/abs/2021Sci...371.1046M}
}

@ARTICLE{GaiaBH2+2023,
       author = {{El-Badry}, Kareem and {Rix}, Hans-Walter and {Cendes}, Yvette and {Rodriguez}, Antonio C. and {Conroy}, Charlie and {Quataert}, Eliot and {Hawkins}, Keith and {Zari}, Eleonora and {Hobson}, Melissa and {Breivik}, Katelyn and {Rau}, Arne and {Berger}, Edo and {Shahaf}, Sahar and {Seeburger}, Rhys and {Burdge}, Kevin B. and {Latham}, David W. and {Buchhave}, Lars A. and {Bieryla}, Allyson and {Bashi}, Dolev and {Mazeh}, Tsevi and {Faigler}, Simchon},
        title = "{A red giant orbiting a black hole}",
      journal = {\mnras},
         year = 2023,
        month = may,
       volume = {521},
       number = {3},
        pages = {4323-4348},
          doi = {10.1093/mnras/stad799},
archivePrefix = {arXiv},
       eprint = {2302.07880},
 primaryClass = {astro-ph.SR},
       adsurl = {https://ui.adsabs.harvard.edu/abs/2023MNRAS.521.4323E}
}

@ARTICLE{Liu+2026,
doi = {10.3847/2041-8213/aea3eb},
url = {https://doi.org/10.3847/2041-8213/aea3eb},
year = {2026},
month = {sep},
publisher = {The American Astronomical Society},
volume = {1009},
number = {2},
pages = {L30},
author = {Liu, Dejian and Chang, Kangteng and Huang, Yao and Li, Yingjie and Shen, Xianjin and Lin, Zehao and Li, Jingjing and Wu, Zhenyu and Shi, Jianrong and Xu, Ye},
title = {High-priority Compact-object Candidates in Young Clusters from the Gaia DR3 Non-Single-Star Catalog},
journal = {\apjl}
}
\bibliographystyle{aasjournalv7}


\end{document}